\documentclass[11pt]{article}
\usepackage[margin=1in]{geometry}
\usepackage{authblk}
\usepackage{caption}
\usepackage{amsmath,amssymb,amsthm}
\usepackage{booktabs}
\usepackage{array}
\usepackage{xcolor}
\usepackage{graphicx}
\usepackage{placeins}
\usepackage{float}
\usepackage{enumitem}
\usepackage[colorlinks=true,linkcolor=blue!50!black,citecolor=blue!50!black,urlcolor=blue!50!black]{hyperref}

\newtheorem{theorem}{Theorem}
\newtheorem{proposition}{Proposition}
\newtheorem{lemma}{Lemma}

\theoremstyle{definition}

\theoremstyle{remark}
\newtheorem{remark}{Remark}

\definecolor{qred}{RGB}{170,30,30}
\newcommand{\R}{\mathbb{R}}
\newcommand{\one}{\mathbf{1}}
\newcommand{\Gr}{\mathrm{Gr}}

\newcommand{\spec}{\operatorname{spec}}
\newcommand{\tr}{\operatorname{tr}}
\newcommand{\Span}{\operatorname{span}}
\newcommand{\polylog}{\operatorname{polylog}}
\let\epsilon\varepsilon

\newcommand{\QGT}{QuantumGrassTop}

\title{A Quantum-Accelerated Grassmannian Framework for   Data Analysis}
\author[1]{Xiang Xiang Wang}
\author[2]{Hsuan-Cheng Wu}
\author[2]{Xiantao Li\thanks{Corresponding author: Xiantao Li (\texttt{xxl12@psu.edu}).}}
\author[1,3,4]{Guo-Wei Wei\thanks{Corresponding author: Guo-Wei Wei (\texttt{guowei.wei@uga.edu}).}}
\affil[1]{Department of Mathematics, University of Georgia, Athens, GA 30602, USA}
\affil[2]{Department of Mathematics, The Pennsylvania State University, University Park, PA 16802, USA}
\affil[3]{Department of Biochemistry and Molecular Biology, University of Georgia, Athens, GA 30602, USA}
\affil[4]{School of Computing, University of Georgia, Athens, GA 30602, USA}

\date{\today}

\begin{document}
\maketitle

\begin{abstract}
Grassmannian representations take data analysis beyond Euclidean space: each data object is encoded as a linear subspace, a point on the Grassmannian, and objects are compared through the geometry of this curved space. When the subspaces are built from spectral invariants of persistent Laplacians,
this requires the smallest positive eigenvalue of every Laplacian in a filtration, a large number of
sparse eigenvalue problems. We propose \QGT{}, a hybrid framework that delegates these problems to a
quantum algorithm and keeps all other steps classical. Quantum eigenvalue algorithms usually target
the smallest eigenvalue of a matrix, but for a persistent Laplacian this is always zero, not the one needed.
For the persistent Laplacians of order zero used here, we show that adding a low-rank matrix, at
negligible classical cost, makes the required eigenvalue the smallest one, and that each problem
separates into blocks given by the connected components. 
On 16,353 viral genomes, we show that this eigenvalue is an effective feature for classification, 
In an ideal classical simulation on more than sixteen thousand viral genomes, a quantum algorithm based on
singular value transformation reaches this accuracy and leaves the classification essentially
unchanged. Its number of queries grows more slowly with the matrix size than the operation counts of
the classical solvers. A synthetic example, the detection of a pore in three-dimensional point
clouds, uses persistent Laplacians of order one. Under a nominal cost model, the quantum computation
is estimated to be cheaper than the classical solvers we tried for most of these clouds. These
results indicate where quantum computation could accelerate the construction of Grassmannian
representations.
\end{abstract}



\section{Introduction}
\label{sec:intro}
A Grassmannian representation provides a way of representing geometric objects as points on a Grassmannian. At its core, a Grassmannian framework involves two main processes: constructing a subspace for each object and comparing the resulting subspaces. Mathematical tools rooted in geometry, algebra, analysis, and topology play important roles in both processes. Taken together, Grassmannian representations provide a powerful mathematical framework for studying subspaces, symmetry, topology, and machine learning.

Specifically, a Grassmannian framework maps a data object to a point of the Grassmannian
$\Gr(r,D)$ of $r$-dimensional subspaces of $\R^{D}$, usually the span of the leading singular
vectors of a matrix of features, and compares two objects through the principal angles between
their subspaces~\cite{edelman1998geometry,absil2004riemannian}. A subspace does not depend on the
basis chosen to describe it, and it changes little
under perturbations that are small compared with the gap between the $r$-th and $(r+1)$-th
singular values~\cite{wedin1972perturbation}. Grassmannian representations are used
in computer vision~\cite{hamm2008grassmann,turaga2011statistical,wang2026quaternionic}, signal
processing~\cite{dong2014clustering}, the analysis of multi-omics and single-cell
data~\cite{ding2019integrative,alfatemi2022patient,wang2026multiscale}, spatial
transcriptomics~\cite{wang2026grassst,cottrell2026storm}, genomics~\cite{li2024exploring}, and
viral classification and phylogenetics~\cite{grasstop2026}.

Quantum algorithms have so far addressed the
comparison. Nghiem~\cite{nghiem2024distances} gave quantum algorithms for distances between
subspaces whose speedup can be exponential in the ambient dimension, provided that the
orthonormal bases are available as sparse oracles or in a quantum random-access memory. In
applications the bases are dense singular vectors, so that loading them may cost as much as the
classical distance computation, which takes $O(Dr^{2})$ operations. Quantum algorithms for linear
systems~\cite{harrow2009hhl}, principal component analysis~\cite{lloyd2014qpca} and singular
value transformation~\cite{gilyen2019quantum} face similar input requirements~\cite{aaronson2015read},
and several of their speedups are also attained by classical sampling algorithms~\cite{tang2019quantum}.

We consider instead the construction of the subspaces, for frameworks in which it is
expensive: the features are algebraic invariants of the persistent spectral theory or persistent combinatorial Laplacians \cite{wang2020persistent}, or simply persistent Laplacians \cite{memoli2022persistent}, of a filtration of simplicial complexes built on point clouds, as in topological data analysis~\cite{su2025topological}. GrassTop~\cite{grasstop2026} is of this type, and, as in Ref.~\cite{hozumi2024kmer}, its features use the persistent
Laplacians of order zero. One viral genome gives $68{,}200$ Laplacians and as many values of the smallest positive
eigenvalue $E$, and the $13{,}645$ genomes of the largest collection give $9.3\times10^{8}$
Laplacians, with matrices of up to $574{,}587$ rows (Section~\ref{sec:instances}); the other
invariants have closed forms (Section~\ref{sec:cheap}). In Ref.~\cite{hozumi2024kmer}, $E$ is
added where the Betti number $\beta_0$ is insufficient, and its computation is noted to be
expensive for long sequences of bacterial genomes. The Laplacians are banded and positive semidefinite, with at most
$742$ non-zero entries per row in the viral data, so that the large ones are sparse, and
their entries are generated from the data at negligible cost, which makes them suitable input
for a quantum computer.

Persistent (combinatorial) Laplacians were introduced as a spectral extension of persistent
homology~\cite{wang2020persistent}. Their kernels recover the persistent
Betti numbers, and their positive eigenvalues record changes in the shape of the data that the
Betti numbers do not detect; they have since been formulated beyond simplicial complexes, for
instance on hypergraphs and cellular sheaves~\cite{wei2025survey}. Software for their harmonic and non-harmonic spectra is available~\cite{wang2021hermes}, and the smallest positive
eigenvalues were found there to be very sensitive to abnormalities in the data. Persistent
Laplacian features have been used in protein engineering~\cite{qiu2023persistent}, in
forecasting the dominance of SARS-CoV-2 variants~\cite{chen2022persistent}, and in the
$k$-mer topology of genomes~\cite{hozumi2024kmer,grasstop2026}, where the smallest positive
eigenvalue complements the Betti numbers.

Quantum algorithms for topological data
analysis~\cite{lloyd2016quantum,hayakawa2022persistent,gyurik2022towards,berry2024analyzing}
estimate Betti numbers or persistent Betti numbers; the algorithms of
Refs.~\cite{lloyd2016quantum,hayakawa2022persistent,gyurik2022towards} estimate them normalized
by the number of simplices, to additive error. Their advantage is limited. For clique complexes given by their vertices and
edges, computing Betti numbers is \#P-hard and approximating them to multiplicative error is
NP-hard, so that quantum algorithms are not expected to solve these problems efficiently in
general; the quantum advantage is at most polynomial in the worst
case~\cite{schmidhuber2023complexity}. A super-quadratic speedup is possible only for
multiplicative error and Betti numbers that grow with the problem
size~\cite{berry2024analyzing}. Quantum algorithms for Mayer homology, a generalization of simplicial homology, target regimes with large Betti numbers to achieve more effective quantum speedups~\cite{nghiem2026mayer}. For the viral point sets considered here,
which lie on a line, all Betti numbers of positive dimension vanish (Lemma~\ref{lem:higher})
and $\beta_0$ has a closed form. The computation for which a quantum computer is needed is
therefore not a Betti number but the first eigenvalue above the kernel.

Quantum eigenvalue algorithms estimate the smallest eigenvalue of a Hermitian matrix, its
ground-state energy~\cite{lin2020near,lin2022heisenberg,dong2022ground,ding2023even}, whereas
$E$ is the smallest \emph{positive} eigenvalue of a persistent Laplacian, whose smallest
eigenvalue is zero. The kernel of a persistent Laplacian of order zero at a given filtration is spanned by the
indicator vectors of the connected components, which here follow from the gaps between consecutive points. Adding a sufficiently
large multiple of the projector onto the kernel therefore gives a positive-definite matrix whose
smallest eigenvalue is exactly $E$ (Proposition~\ref{prop:deflation}), and protects the estimate against
components of the quantum state in the kernel (Proposition~\ref{prop:restriction} in the Supporting Information). The
computation of $E$ thus becomes a standard ground-state problem, in the spirit of the
operator-level reformulation of Ref.~\cite{leng2026operator};
Figure~\ref{fig:qgt} shows where it enters the construction. The error of phase estimation
when the input is only an approximate eigenvector has been analyzed in
Ref.~\cite{li2022some}. Harmonic lattice dynamics has been recast as a Schr\"odinger equation
with a sparse Hermitian Hamiltonian by factorizing its dynamical
matrix~\cite{li2025exponential}, and the Laplacians here factor in a similar way,
$L=\partial_1\partial_1^{\top}$ (Remark~\ref{rem:ff}); wave equations discretized in one and two
dimensions have been simulated on a trapped-ion processor~\cite{shringi2026structure}. Whether such a quantum
computation is worthwhile depends on three questions: whether $E$ is a useful feature, which
eigenvalue problems a quantum computation would treat, and how accurately $E$ must be computed.

This paper makes three contributions toward computing persistent Laplacian features on a
quantum computer. First, we reformulate the computation of these features as ground-state
problems: only $E$
requires an eigenvalue computation, and $E$ is the ground-state energy of an explicit
positive-definite matrix, the sum of the Laplacian and a low-rank projector, which can be
treated block by block or as a whole. Second, we
determine on viral genomes the requirements that a quantum computation of $E$ must meet: we show
that $E$ is an effective feature, characterize the eigenvalue problems that arise, and
determine the error in $E$ that the downstream analysis tolerates; an ideal simulation of the quantum algorithm shows that its estimates meet this tolerance. We make no claim of a
speedup at the sizes of the viral data. The Laplacians and the classical reference values of $E$ provide a benchmark for
quantum estimates. Third, we construct a synthetic example that is independent of the
viral data: point clouds in three dimensions, some of which are crossed by a pore, a thin channel of
low density. The pore lowers the smallest positive eigenvalue of the persistent Laplacian of
order one, which helps to detect it. The matrices are large, sparse and without band structure, and the quantum computation
is estimated to cost less than the classical solvers we tried for most of the clouds.

Section~\ref{sec:features} recalls the persistent Laplacian features and shows that only $E$ requires an
eigenvalue computation; Section~\ref{sec:quantumE} gives the quantum computation of $E$;
Section~\ref{sec:qgt} describes \QGT{} for viral genomes and the matrices that arise;
Section~\ref{sec:application} shows on viral genomes that $E$ is an effective feature and determines the
accuracy to which it must be computed, examines how the cost grows with the matrix size, and presents the synthetic example
(Section~\ref{sec:channel}); and Section~\ref{sec:discussion}
discusses the results. Background and proofs are given in the Supporting Information.

\section{Persistent Laplacian features and the eigenvalue $E$}
\label{sec:features}
This section recalls how a Grassmannian representation is built from persistent Laplacian
features and
shows that, of the four invariants, only $E$ requires an eigenvalue computation. Background on
Grassmannians and on quantum eigenvalue algorithms is given in
Sections~\ref{sec:background} and~\ref{sec:quantum} of the Supporting Information, and proofs in
Section~\ref{app:details-features}.

\subsection{Grassmannian representations}
\label{sec:representation}
Let each data object $S$ be described by a feature matrix $Z_S\in\R^{D\times T}$, let
$1\le r<\min(D,T)$, and let $Z_S=\sum_{i}\sigma_iu_iv_i^{\top}$ be a singular value
decomposition. If $\sigma_r>\sigma_{r+1}$, we define
\begin{equation}
\Phi(S)=\Span(u_1,\dots,u_r)\in\Gr(r,D).
\label{eq:grassmann}
\end{equation}
Two objects $S$ and $R$ are compared through the principal angles
$\theta_1,\dots,\theta_r$ between their subspaces, by the distance
\begin{equation}
d\bigl(\Phi(S),\Phi(R)\bigr)=\Bigl(\sum_{i=1}^{r}\sin^{2}\theta_i\Bigr)^{1/2}
\label{eq:maindistance}
\end{equation}
(Supporting Information, Section~\ref{sec:grassmann}).
If $\widehat Z_S$ is a perturbation of $Z_S$ and
$\delta=\sigma_r(\widehat Z_S)-\sigma_{r+1}(Z_S)>0$, Wedin's
theorem~\cite{wedin1972perturbation} gives
\begin{equation}
d\bigl(\Phi(S),\widehat\Phi(S)\bigr)=\lVert\sin\Theta\rVert_F
\le\frac{\sqrt2\,\lVert\widehat Z_S-Z_S\rVert_F}{\delta},
\label{eq:wedin}
\end{equation}
where $\Theta$ is the diagonal matrix of principal angles between $\Phi(S)$ and the
subspace $\widehat\Phi(S)$ obtained from $\widehat Z_S$. Since $T$ is small here, $\Phi(S)$
is computed from the $T\times T$ Gram matrix $Z_S^{\top}Z_S$ in $O(DT^{2}+T^{3})$
operations.

\subsection{Persistent Laplacians and the invariant $E$}
\label{sec:construction}
Let $S$ be a data object, and suppose that $S$ determines a finite point set
$P_x(S)\subset\R$ for every element $x$ of an index set $\mathcal X$ of cardinality $M$. In
the genomic application $x$ is a $k$-mer and $P_x(S)$ is the set of its starting positions
in the sequence $S$ (Section~\ref{sec:instantiation}). Write $P_x(S)=\{p_1<\dots<p_n\}$,
$n=n_x$.

For $\rho\ge0$, let $X_x(\rho)$ be the Vietoris--Rips complex of $P_x(S)$ at scale $\rho$:
its vertices are $1,\dots,n$, and a set of vertices spans a simplex whenever the corresponding
points are pairwise at distance at most $\rho$. If $\rho\le\rho'$, then
$X_x(\rho)\subseteq X_x(\rho')$, so that the scales define a filtration. Let $C_q(\rho)$ be the
real vector space spanned by the oriented $q$-simplices of $X_x(\rho)$ and
$\partial_q^{\rho}:C_q(\rho)\to C_{q-1}(\rho)$ the boundary map. For $\rho\le\rho'$, let
$\partial_{q+1}^{\rho,\rho'}:C_{q+1}^{\rho,\rho'}\to C_q(\rho)$ be the restriction of
$\partial_{q+1}^{\rho'}$ to the subspace $C_{q+1}^{\rho,\rho'}$ of $(q+1)$-chains of $X_x(\rho')$
whose boundary lies in $C_q(\rho)$. With the inner products in which the oriented simplices are
orthonormal, and with ${}^{*}$ denoting the adjoint, the \emph{persistent Laplacian} of order $q$
is~\cite{wang2020persistent,memoli2022persistent}
\begin{equation}
\Delta_q^{\rho,\rho'}=\partial_{q+1}^{\rho,\rho'}\bigl(\partial_{q+1}^{\rho,\rho'}\bigr)^{*}
+\bigl(\partial_q^{\rho}\bigr)^{*}\partial_q^{\rho}:\ C_q(\rho)\to C_q(\rho).
\label{eq:persistentlaplacian}
\end{equation}
The dimension of its kernel is the persistent Betti number $\beta_q^{\rho,\rho'}$, and its
positive eigenvalues describe changes in the shape of the point set that the Betti numbers do
not detect~\cite{wang2020persistent,memoli2022persistent,hozumi2024kmer}. For $\rho=\rho'$ it
is the combinatorial Laplacian of order $q$ of $X_x(\rho)$~\cite{eckmann1944}.

The features of Refs.~\cite{hozumi2024kmer,grasstop2026} use the persistent Laplacian of order
zero. Since all vertices are present at every scale, $C_0(\rho)=C_0(\rho')$, the boundary of
every edge of $X_x(\rho')$ lies in $C_0(\rho)$, so that $C_1^{\rho,\rho'}=C_1(\rho')$, and
$\partial_0=0$; hence, writing $\partial_1^{\rho'}$ as a matrix in the bases of simplices,
$\Delta_0^{\rho,\rho'}=\partial_1^{\rho'}(\partial_1^{\rho'})^{\top}=\Delta_0^{\rho',\rho'}$
depends only on the larger scale~\cite{memoli2022persistent}. The persistent Laplacians of order
zero of the filtration are therefore the matrices $L_x(\rho)=\Delta_0^{\rho,\rho}$, $\rho\ge0$,
which we call the Laplacians for short. Their entries follow directly from the points.

\begin{lemma}
\label{lem:matrix}
For $\rho\ge0$, let $d_i=\#\{j\ne i:|p_i-p_j|\le\rho\}$. Then $L_x(\rho)\in\R^{n\times n}$ has
diagonal entries $d_i$, and for $i\ne j$ its entry $(i,j)$ is $-1$ if $|p_i-p_j|\le\rho$ and
$0$ otherwise.
\end{lemma}

Being of order zero, $L_x(\rho)$ is block diagonal with respect to the connected components of
$X_x(\rho)$ (Lemma~\ref{lem:kernel}). Since the points lie on a line and are indexed in
increasing order, each block occupies consecutive indices and the non-zero entries of each row
are contiguous (Lemma~\ref{lem:line}). Persistent Laplacians of order $q\ge1$ need not have
this structure: they can couple simplices of different components of $X_x(\rho)$ that are
joined in $X_x(\rho')$.

We fix scales $0=\rho_0<\rho_1<\dots<\rho_{T-1}$ and, for each spectral invariant $g$ in a
finite set $\mathcal F$, form the matrix $G_g\in\R^{M\times T}$ with entries
$G_g[x,t]=g\bigl(L_x(\rho_t)\bigr)$. With fixed positive weights $c_g$ the feature matrix
is
\begin{equation}
Z_S=\begin{bmatrix}c_{g_1}G_{g_1}\\ \vdots\\ c_{g_{|\mathcal F|}}G_{g_{|\mathcal F|}}\end{bmatrix}
\in\R^{D\times T},\qquad D=|\mathcal F|\,M,
\label{eq:Z}
\end{equation}
and the representation of $S$ is $\Phi(S)$ as in~\eqref{eq:grassmann}
(Figure~\ref{fig:qgt}).

The set $\mathcal F$ consists of four spectral invariants. For a Laplacian $L\in\R^{n\times n}$ we write $\beta_0=\dim\ker L$ and denote the positive
eigenvalues by $0<\lambda_1^{+}\le\lambda_2^{+}\le\dots\le\lambda_{n-\beta_0}^{+}$. The complex
$X_x(\rho)$ has connected components with vertex sets $V_1,\dots,V_{\beta_0}$, of cardinalities
$m_c=|V_c|$, and $\one_c\in\R^{n}$ is the indicator vector of $V_c$. We use the four
invariants of Refs.~\cite{hozumi2024kmer,grasstop2026},
\begin{equation}
\beta_0,\qquad E=\lambda_1^{+},\qquad
\mathrm{MEANP}=\frac{1}{n-\beta_0}\sum_{j}\lambda_j^{+},\qquad
\mathrm{STDP}=\Bigl(\frac{1}{n-\beta_0}\sum_{j}(\lambda_j^{+})^{2}-\mathrm{MEANP}^{2}\Bigr)^{1/2},
\label{eq:invariants}
\end{equation}
where MEANP and STDP are the mean and the standard deviation of the positive eigenvalues,
with the convention that $E=\mathrm{MEANP}=\mathrm{STDP}=0$ when $L=0$.

\begin{lemma}[{\cite[Ch.~1]{brouwer2012spectra}; \cite{horn2012matrix}}]
\label{lem:kernel}
$\ker L=\Span(\one_1,\dots,\one_{\beta_0})$; in particular $\beta_0$ is the number of
connected components. Moreover $\spec(L)\subset[0,2d_{\max}]$, where
$d_{\max}=\max_id_i$.
\end{lemma}

Since $L$ is block diagonal with respect to the partition $V_1,\dots,V_{\beta_0}$, $E$ is the
minimum, over the components with at least two vertices, of the smallest positive eigenvalue
of the corresponding diagonal block.

\subsection{Only $E$ requires an eigenvalue computation}
\label{sec:cheap}
The reference implementation of Refs.~\cite{hozumi2024kmer,grasstop2026} obtains $\beta_0$
from persistent homology and $E$, MEANP and STDP from a full dense eigendecomposition of each
Laplacian. For the one-dimensional point sets of the genomic application, three of the four invariants do
not require the spectrum. The following statements are elementary: the description of the
components is the single-linkage clustering of points on a line, and the traces follow from
the entries in Lemma~\ref{lem:matrix}~\cite{brouwer2012spectra}. We state them because they
determine which part of the computation is left for an eigenvalue algorithm.

\begin{lemma}
\label{lem:line}
Let $p_1<\dots<p_n$ and $\rho\ge0$. For each $i$ the neighborhood
$\{j\ne i:|p_j-p_i|\le\rho\}$ is the set of indices in an interval $[\ell_i,h_i]$ other
than $i$. The connected components of $X_x(\rho)$ are the maximal sets of
consecutive indices $\{a,a+1,\dots,b\}$ with $p_{i+1}-p_i\le\rho$ for $a\le i<b$.
Consequently
\begin{equation}
\beta_0=1+\#\{\,i: p_{i+1}-p_i>\rho\,\}.
\label{eq:beta0}
\end{equation}
\end{lemma}

\begin{lemma}
\label{lem:higher}
Every connected component of $X_x(\rho)$ is contractible. In particular
$\beta_q\bigl(X_x(\rho)\bigr)=0$ and $\beta_q^{\rho,\rho'}=0$ for all $q\ge1$ and all
$0\le\rho\le\rho'$.
\end{lemma}

\begin{proposition}
\label{prop:closed}
With $d_i=h_i-\ell_i$ as in Lemma~\ref{lem:line},
\begin{equation}
\tr L=\sum_{i=1}^{n}d_i,\qquad \tr L^{2}=\sum_{i=1}^{n}d_i^{2}+\sum_{i=1}^{n}d_i,
\label{eq:traces}
\end{equation}
so that $\mathrm{MEANP}=\tr L/(n-\beta_0)$ and
$\mathrm{STDP}^{2}=\tr L^{2}/(n-\beta_0)-\mathrm{MEANP}^{2}$ whenever $n>\beta_0$. The
invariants $\beta_0$, $\mathrm{MEANP}$ and $\mathrm{STDP}$ at one scale can be computed in
$O(n\log n)$ operations, and $\beta_0$ at all $T$ scales in $O(n\log n+T\log n)$
operations.
\end{proposition}

The invariant $E$ is therefore the only one that requires spectral information;
Section~\ref{sec:quantumE} shows how it can be computed on a quantum computer.

\section{Quantum computation of $E$}
\label{sec:quantumE}
This section shows that $E$ is the ground-state energy of an explicit positive-definite matrix,
the sum of the Laplacian and a projector of rank $\beta_0$ (Section~\ref{sec:groundstate}), states the quantum algorithm that estimates it
(Section~\ref{sec:algorithm}), and discusses the preparation of the initial state that the
algorithm requires (Section~\ref{sec:initial}). Details are given in
Sections~\ref{app:details-features}--\ref{app:details-state} of the Supporting Information.
In this section, the cost of the quantum computation is given as the number of queries to the block-encoding of
$F_c$; the circuits that implement this block-encoding and prepare the initial state are not
constructed here.

\subsection{$E$ as a ground-state energy}
\label{sec:groundstate}
The invariant $E$ is needed for each of the $MT$ Laplacians $L_x(\rho_t)$ that enter $Z_S$.
It is the smallest positive eigenvalue of $L$, not its smallest eigenvalue, which is zero with
multiplicity $\beta_0$. This distinction matters for quantum computation. The quantum
algorithms recalled in Section~\ref{sec:quantum} of the Supporting Information estimate the smallest eigenvalue of a
Hermitian matrix, its ground-state energy, and applied to $L$ they would return zero. We
therefore construct a matrix whose smallest eigenvalue is $E$. This is possible because the
eigenvectors of the zero eigenvalue of a persistent Laplacian of order zero are known without any eigenvalue
computation: by Lemma~\ref{lem:kernel} they are spanned by the indicator vectors of the
connected components, and by Lemma~\ref{lem:line} the components are the runs of consecutive
points whose gaps do not exceed $\rho$. Adding a multiple of the orthogonal projector onto
these vectors raises the zero eigenvalues and leaves all other eigenvalues unchanged.

\begin{proposition}
\label{prop:deflation}
Let $L$ be the persistent Laplacian of order zero of a complex with connected components
$V_1,\dots,V_{\beta_0}$, and assume
$n>\beta_0$. Let
\begin{equation}
P=\sum_{c=1}^{\beta_0}\frac{\one_c\one_c^{\top}}{m_c},\qquad H_\gamma=L+\gamma P,\qquad\gamma>0.
\label{eq:deflate}
\end{equation}
Then $P$ is the orthogonal projector onto $\ker L$,
$\spec(H_\gamma)=\{\gamma\}\cup\{\lambda_1^{+},\dots,\lambda_{n-\beta_0}^{+}\}$, and $H_\gamma$
is positive definite. In particular $\lambda_{\min}(H_\gamma)=E$ for every $\gamma\ge E$,
and the choice $\gamma=2d_{\max}$ is admissible.
\end{proposition}

The construction of $H_\gamma$ is classical and inexpensive: $P$ consists of $\beta_0$ constant
diagonal blocks, $H_\gamma$ has the block structure of $L$, and $P$ and $\gamma=2d_{\max}$ are
obtained in $O(n)$ operations from the sorted points. In the terminology of quantum algorithms, $E$ is the ground-state
energy of $H_\gamma$, and the algorithms of
Refs.~\cite{lin2020near,lin2022heisenberg,dong2022ground,ding2023even} apply directly. The lifting
also protects the estimate against components of the initial state in $\ker L$, which would
otherwise produce the value $0$ (Proposition~\ref{prop:restriction} in
Section~\ref{app:S-restriction} of the Supporting Information).

\label{sec:components}The problem also separates by components. The
Laplacian is block diagonal with blocks $L_c$ of order $m_c$, whose largest diagonal entry we
denote by $d_c=\max_{i\in V_c}d_i$, and
\begin{equation}
E=\min_{c:\,m_c\ge2}E_c,\qquad E_c=\lambda_2(L_c),
\label{eq:Ecomponents}
\end{equation}
where $\lambda_2(L_c)$ is the second-smallest eigenvalue of $L_c$, the first positive one
since the kernel of $L_c$ is spanned by $\one$. This is a property of
block-diagonal matrices and is how the classical reference values are computed
(Section~\ref{sec:refdata}). Two kinds of components need no computation: a component with
one vertex contributes nothing, and a component in which all points lie within $\rho$ of each
other spans a single simplex of $X_x(\rho)$, and then $E_c=m_c$. We denote the order of the largest block by
\begin{equation}
m_{\max}(x,t)=\max_{c}\,m_c.
\label{eq:mmax}
\end{equation}

For a quantum computation we treat the components separately. By
Proposition~\ref{prop:deflation} with a single component, each $E_c$ is the smallest eigenvalue of
$H_c=L_c+\gamma_c\one\one^{\top}/m_c$ with $\gamma_c=2d_c$, a problem of order $m_c$ on $\lceil\log_2m_c\rceil$ system
qubits, and $E$ is the minimum of the estimates. The number of problems for one Laplacian equals
the number of components that are neither single vertices nor single simplices, and the largest
has order $m_{\max}$. Treating the whole matrix $H_\gamma$ at once is discussed in
Section~\ref{app:S-formulations} of the Supporting Information.

\begin{remark}[Frustration-free structure]
\label{rem:ff}
For an edge $e=\{i,j\}$ of $X_x(\rho)$ with $i<j$, let $b_e=e_i-e_j$, which up to sign is the
column of $\partial_1$ for $e$. Then $L=\sum_eb_eb_e^{\top}=\partial_1\partial_1^{\top}$. Each term
$b_eb_e^{\top}$ is positive semidefinite, and every vector in $\ker L$ is annihilated by
every term, since $b_e^{\top}\one_c=0$. In the terminology of quantum many-body physics,
$L$ is a frustration-free Hamiltonian whose ground space is known explicitly, and $E$ is
the energy of its first excited level. The non-zero singular values of
$\partial_1$ are the square roots of the positive eigenvalues of $L$, and
Section~\ref{sec:algorithm} obtains $E_c$ from the smallest singular value of an augmented
incidence matrix.
\end{remark}

\subsection{Quantum algorithm}
\label{sec:algorithm}

The incidence factorization in  Remark~\ref{rem:ff} allows us to
estimate $E_c$ through singular values. For a connected component
$V_c$ with $m_c\geq2$, let $C_c=\partial_{1,c}^{\top}$ be its
edge-by-vertex incidence matrix, so that $L_c=C_c^{\top}C_c$.
Set $s_c=\one_c/\sqrt{m_c}$ and $\gamma_c=2d_c$, and define
\begin{equation}
\label{eq:augmented-incidence-factor}
F_c=
\begin{pmatrix}
C_c\\
\sqrt{\gamma_c}\,s_c^{\top}
\end{pmatrix}.
\end{equation}
Then
\begin{equation}
\label{eq:factor-smallest-singular-value}
F_c^{\top}F_c
=L_c+\gamma_c s_cs_c^{\top}
=H_c,
\qquad
\sigma_{\min}(F_c)=\sqrt{E_c}.
\end{equation}
Thus the required feature is the square of the smallest singular
value of $F_c$. We apply quantum singular value transformation
(QSVT) directly to a block encoding of $F_c$, using singular-value
threshold tests to locate $\sqrt{E_c}$ and refining the search until
the squared endpoints differ by at most $2\epsilon$.
This combines QSVT~\cite{gilyen2019quantum} with coherent threshold
detection following Lin and Tong~\cite{lin2020near}.

The factor also admits a useful normalization. Each row of $C_c$
has two nonzero entries and each column has at most $d_c$.
With coherent access to their locations and values, the standard
sparse block-encoding construction ~\cite[Lemma~48]{gilyen2019quantum} has normalization $\sqrt{2d_c}$.
Combining this encoding with the additional row in
\eqref{eq:augmented-incidence-factor}, implemented using preparation
of $s_c$, gives
\begin{equation}
\label{eq:factor-normalization}
\alpha_{F,c}=\sqrt{2d_c+\gamma_c}=2\sqrt{d_c}.
\end{equation}
The cost of implementing these access operations is charged
separately from their query count.

\begin{theorem}[Smallest positive eigenvalue from the incidence factor]
\label{thm:factor-energy-estimation}
Let $F_c$ be defined by \eqref{eq:augmented-incidence-factor}.
Suppose that an exact rectangular block encoding $U_{F_c}$ of
$F_c/\alpha_{F,c}$ is available, with known
$\alpha_{F,c}\geq\|F_c\|$, together with the required signal
reflections. Its input signal space is the $m_c$-dimensional
vertex space.

Let $U_{\phi_c}$ prepare a normalized state $|\phi_c\rangle$ in
this space. Assume a known squared-overlap lower bound
\begin{equation}
\label{eq:factor-overlap-promise}
\|\Pi_{E_c}|\phi_c\rangle\|^2\geq\eta_c>0,
\end{equation}
where $\Pi_{E_c}$ is the orthogonal projector onto the eigenspace
of $H_c$ with eigenvalue $E_c$. The preparation and block-encoding
circuits, their inverses, and their required controlled versions
are available.

For $0<\epsilon<\alpha_{F,c}^2$ and
$0<\delta_c<1/2$, an adaptive QSVT threshold-search algorithm
returns $\widehat E_c\geq0$ such that
\begin{equation}
\label{eq:factor-energy-guarantee}
\Pr\!\left[|\widehat E_c-E_c|\leq\epsilon\right]
\geq1-\delta_c.
\end{equation}
Its expected number of calls to $U_{F_c}$ and its inverse is
\begin{equation}
\label{eq:factor-energy-query-cost}
\widetilde O\!\left(
\frac{\alpha_{F,c}
      \bigl(\sqrt{E_c}+\sqrt{\epsilon}\bigr)}
     {\epsilon\sqrt{\eta_c}}
\right),
\end{equation}
and it uses
$\widetilde O(\eta_c^{-1/2})$ calls to $U_{\phi_c}$ and its inverse.
These counts include required controlled calls.
Here $\widetilde O$ suppresses logarithmic factors in
$2+\alpha_{F,c}^2/\epsilon$, $2/\eta_c$, and $2/\delta_c$.
The algorithm does not require prior knowledge of $E_c$ or a
lower bound on the separation between $E_c$ and the next
distinct eigenvalue.

In particular, with \eqref{eq:factor-normalization}, the expected
factor-oracle count is
\begin{equation}
\label{eq:factor-energy-degree-cost}
\widetilde O\!\left(
\frac{\sqrt{d_c}
      \bigl(\sqrt{E_c}+\sqrt{\epsilon}\bigr)}
     {\epsilon\sqrt{\eta_c}}
\right).
\end{equation}
\end{theorem}

The square-root dependence arises because the algorithm resolves
singular values before squaring the result. Near the target, the
required singular-value resolution is of order
$\epsilon/(\sqrt{E_c}+\sqrt{\epsilon})$.
Applying the theorem to each component and taking the minimum
gives an estimate of $E=\min_c E_c$. For $B$ component estimates,
assigning failure probability $\delta/B$ to each ensures overall
additive error at most $\epsilon$ with probability at least
$1-\delta$.

The potential computational advantage is in the component size $m_c$.
Classical iterative eigensolvers store and update vectors with $m_c$
entries. Even using the interval structure of  the Laplacians, which permits
a matrix--vector product in $O(m_c)$ operations, $k_c$ iterations require
$O(m_c k_c)$ work, apart from preprocessing and orthogonalization.
The quantum algorithm instead represents a vector using
$\lceil\log_2 m_c\rceil$ system qubits and returns only the scalar $E_c$.
If the factor-access and initial-state preparation circuits have
polylogarithmic cost in $m_c$, its expected gate complexity is
\[
\widetilde O\!\left(
\frac{\sqrt{d_c}\bigl(\sqrt{E_c}+\sqrt{\epsilon}\bigr)}
     {\epsilon\sqrt{\eta_c}}\,
\polylog(m_c)
\right).
\]
Thus, when degree, spectral scale, accuracy, and initial overlap remain
controlled, the quantum computation can replace the explicit-vector
dependence on $m_c$ by polylogarithmic dependence. This comparison concerns
the spectral computation after the required data-access structures have
been constructed.

The remaining parameters determine when this improvement is useful.
A smaller initial overlap increases the cost as $\eta_c^{-1/2}$,
and requesting finer accuracy increases the estimation cost.
For relative accuracy $\epsilon=rE_c$, with $0<r<1$, the factor-oracle
count becomes  (Supporting Information, Section~\ref{app:S-proof-theorem})
\[
\widetilde O\!\left(
\frac{1}{r\sqrt{\eta_c}}\sqrt{\frac{d_c}{E_c}}
\right).
\]
Consequently, decreasing $E_c$ under increasing component size can
offset the favorable dependence on $m_c$. Classical eigensolvers may
also have favorable spectral dependence and substantially better
precision dependence, so the theorem does not establish an advantage
in every parameter  regime. The relevant comparison is therefore on components
that remain after classical screening, at the same output accuracy,
including data preparation and any preprocessing reused across scales.

\subsection{State preparation for eigenvalue estimation}
\label{sec:initial}
Eigenvalue estimation requires an initial state whose squared overlap $\eta$ with the target
eigenvector is not small, and the number of queries in
Theorem~\ref{thm:factor-energy-estimation} grows as $\eta^{-1/2}$; this is the standard assumption of ground-state
algorithms~\cite{lin2022heisenberg,leng2026operator}. We consider a candidate state that
requires no eigenvalue computation; a second candidate, the eigenvector obtained at the previous
scale, is discussed in Section~\ref{app:S-warm} of the Supporting Information. The state is suggested by a component whose edges join only consecutive points
(Remark~\ref{rem:fd} of the Supporting Information), for which $E_c$ has the eigenvector $\cos(\pi(i-\tfrac12)/m)$,
$i=1,\dots,m$: we call the normalized vector with
these entries the \emph{cosine state} of a component with $m$ vertices. It depends only on
$m$, not on the positions, and is orthogonal to $\one_c$. For an equally spaced component with
spacing $h$ and $h\le\rho<2h$ it is an exact eigenvector (Remark~\ref{rem:fd}), and in general its quality is measured by its residual, through the
following classical bounds.

\begin{proposition}[Residual bounds]
\label{prop:residual}
Let $L_c$ be the Laplacian of a connected component, with eigenvalues
$0=\lambda_1<\lambda_2=E_c\le\lambda_3\le\cdots$, and let $\phi\perp\one_c$ be a unit vector
with Rayleigh quotient $a=\phi^{\top}L_c\phi$ and residual $\zeta=\lVert L_c\phi-a\phi\rVert$. If
$\lambda_3>a$, then
\begin{equation}
a-\frac{\zeta^{2}}{\lambda_3-a}\;\le\;E_c\;\le\;a
\qquad\text{and}\qquad
\eta\;\ge\;1-\frac{\zeta^{2}}{(\lambda_3-a)^{2}},
\label{eq:residual}
\end{equation}
where $\eta$ is the squared norm of the projection of $\phi$ onto the eigenspace of $E_c$. The
same bounds hold with $\lambda_3$ replaced by any lower bound $\ell$ of $\lambda_3$ with
$\ell>a$, and with $L_c$ replaced by $H_c$, since $H_c\phi=L_c\phi$ for $\phi\perp\one_c$.
\end{proposition}

The first inequality is Temple's bound and the second the residual bound used
in~\cite[Lemma~1]{li2022some}, both classical~\cite{saad2011numerical}. They show that an
initial state with small residual relative to the separation $\lambda_3-a$ has an overlap close
to one, so that the factor $\eta^{-1/2}$ in the number of queries is close to one. For general components
we measure the overlap of the cosine state directly (Section~\ref{sec:overlap}), and
Lemma~\ref{lem:S-cosine-overlap} of the Supporting Information bounds it from below without spectral information.

\section{\QGT{} for viral genomes}
\label{sec:qgt}
We now turn to viral genomes and ask which eigenvalue problems arise there. We first describe how a genome
becomes a point of a Grassmannian, and then examine the size, the sparsity and the block structure of
the resulting Laplacians, on which the cost of computing $E$ depends.

\subsection{Framework: from genomes to Grassmannian representations}
\label{sec:instantiation}
\begin{figure}[t]
\centering
\includegraphics[width=\textwidth]{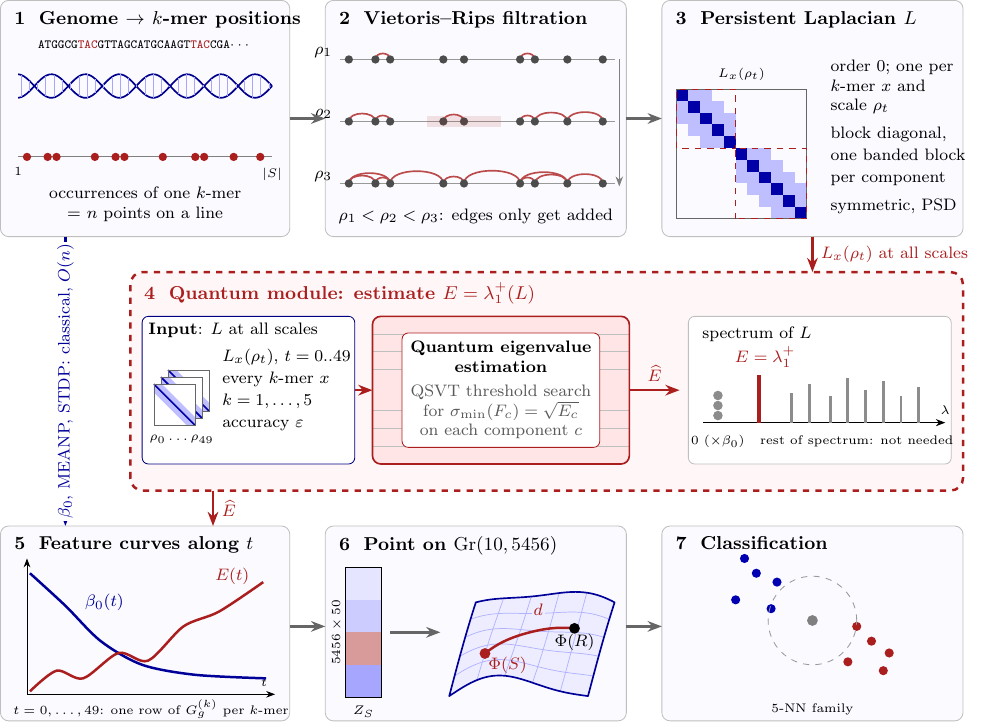}
\caption{\QGT{} applied to viral genomes. Classical steps (blue) produce the $k$-mer point
sets (1), the Vietoris--Rips filtration (2) and the persistent Laplacians of order zero at all
scales (3); since the points lie on a line and are indexed in increasing order, each of these
matrices is block diagonal, with one banded block per connected component. The quantum module
(4, red) returns an estimate $\widehat E$ of the smallest positive eigenvalue of a
Laplacian; the remaining invariants are computed classically. The invariants form curves
along the filtration (5), whose stacked matrix is reduced to a point of a Grassmannian
(6); distances between these points are used for classification (7).}
\label{fig:qgt}
\end{figure}

\QGT{} represents each genome by a point on a Grassmannian, as GrassTop does, and
differs from it only in how the smallest positive eigenvalue $E$ is obtained
(Figure~\ref{fig:qgt}). The construction starts from the positions of the $k$-mers,
$k=1,\dots,5$~\cite{hozumi2024kmer,grasstop2026}. For a fixed $k$-mer $x$, its starting
positions in the genome $S$ form a set $P_x(S)$ of $n_x$ points on a line, and joining two
occurrences whenever they are at most $\rho_t$ apart gives one Vietoris--Rips complex for each of the $T=50$
scales $\rho_t=t\cdot50\cdot4^{k-1}/49$, $t=0,\dots,49$; the factor $4^{k-1}$ compensates for
the expected density $4^{-k}$ of a given $k$-mer. As the scale grows, simplices are added but never removed, and the connected components,
which by Lemma~\ref{lem:line} are runs of consecutive occurrences, merge. Each complex has a
persistent Laplacian of order zero $L_x(\rho_t)$, an $n_x\times n_x$ matrix that is block diagonal with one block per
component. A genome thus gives one Laplacian for each of the $M=1{,}364$ $k$-mers and each
scale, $68{,}200$ in all. Figure~\ref{fig:example} in Section~\ref{app:S-laplacians} of the Supporting Information shows three of them for a $3$-mer
in a short sequence.

From each Laplacian only four invariants are kept. Three of them, $\beta_0$, MEANP and STDP,
follow from the gaps between consecutive occurrences and from the diagonal entries
(Proposition~\ref{prop:closed}), without any eigenvalue computation. The fourth, $E$, is the
one eigenvalue that the construction needs, and this is where the quantum computation enters:
given the sorted occurrences, the scale and the components, it returns an estimate
$\widehat E$ within a prescribed accuracy $\varepsilon$, and $\widehat E$ is used in place of
$E$ from then on. Everything after this step is classical. Followed along the scales, each
invariant of a $k$-mer gives a curve; the weighted curves of all $k$-mers form the feature
matrix $Z_S\in\R^{5{,}456\times50}$ of~\eqref{eq:Z}, and its leading $r=10$ left singular vectors
span the representation $\Phi(S)$ (weights in Section~\ref{app:S-representation} of the Supporting Information). Genomes are then compared through the distance~\eqref{eq:maindistance}
between their representations, which we use for nearest-neighbor classification.

\subsection{Size and structure of the Laplacians}
\label{sec:instances}
\begin{figure}[p]
\centering
\includegraphics[width=\textwidth]{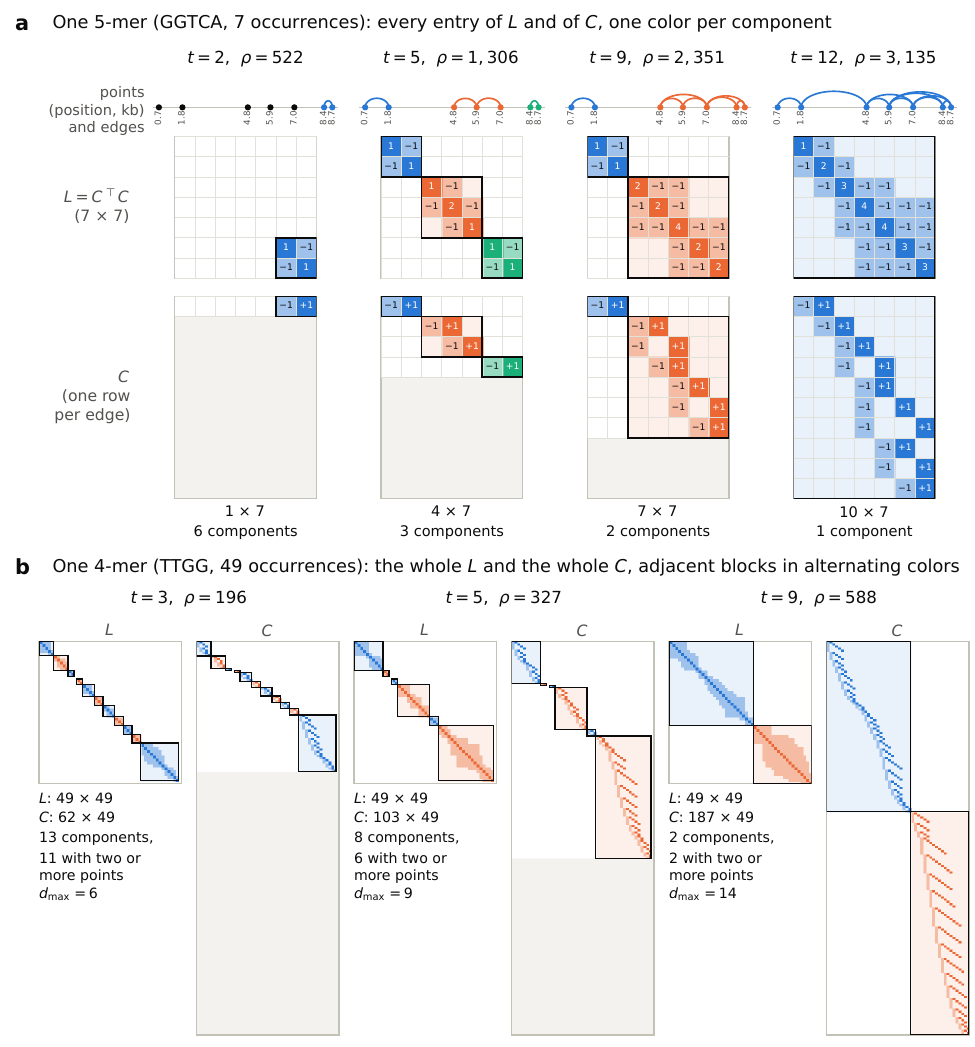}
\caption{The persistent Laplacians of order zero $L=L_x(\rho_t)$ and the incidence matrices
$C=\partial_1^{\top}$ of $X_x(\rho_t)$, which factor them as $L=C^{\top}C$, for one genome of
the NCBI collection (human immunodeficiency virus~1, NC\_001802.1, $9{,}181$ nucleotides)
across the filtration index $t$. Columns of $L$ and $C$ are indexed by the occurrences in
increasing order of position, and rows of $C$ by the edges $[i,j]$, $i<j$, in lexicographic
order; the row of $[i,j]$ has $-1$ in column $i$ and $+1$ in column $j$. Each connected
component with at least two vertices has one color, used for its block $L_c$ of $L$, its
block $C_c$ of $C$ and, in (a), its points and edges; black outlines mark the blocks. Dark
cells are the diagonal entries of $L$ and the entries $+1$ of $C$, light cells the entries
$-1$, and white or pale cells zeros. (a)~One $5$-mer: its occurrences drawn to scale, with
their positions in kb below, the edges at radius $\rho_t$, and all entries of $L$ and of $C$;
rows of $C$ beyond the number of edges are shaded gray. (b)~One $4$-mer: the whole matrices
$L$ and $C$, with the rows of $C$ drawn at a common height smaller than the width of a column;
adjacent blocks alternate between two colors.}
\label{fig:laplacians}
\end{figure}

The $68{,}200$ Laplacians of a genome differ widely in size and structure. Each of them
factors as $L_x(\rho_t)=C^{\top}C$ with the incidence matrix $C=\partial_1^{\top}$
(Remark~\ref{rem:ff}), and the quantum computation of Section~\ref{sec:algorithm} acts on
the blocks of $C$, so Figure~\ref{fig:laplacians} shows $L$ and $C$ together. Both matrices are
block diagonal with one block per connected component, since an edge joins two vertices of the same
component and components are runs of consecutive vertices (Lemma~\ref{lem:line}). The block $C_c$, of
size $e_c\times m_c$ with $e_c$ the number of edges of the component, satisfies $L_c=C_c^{\top}C_c$;
each of its rows has exactly two non-zero entries, $-1$ and $+1$. As the scale grows, every new edge
adds a row to $C$ while the number of columns stays fixed, and blocks merge: for the $4$-mer in
panel~(b) the number of components drops from $13$ to $2$ between $t=3$ and $t=9$. When a single
component remains, the eigenvalue problem for $E$ has the full order $n$.

Table~\ref{tab:datasets} gives the number and the size of the matrices for each of the four
NCBI collections, which contain from $4.8\times10^{8}$ to $9.3\times10^{8}$ matrices. A matrix
has size $n\times n$, where $n$ is the number of occurrences of the $k$-mer $x$ in the sequence,
and $n$ therefore grows with the length of the sequence and decreases with $k$. The collections
contain many short sequences, for which $n$ is small, together with large DNA viruses for which
$n$ exceeds $5\times10^{5}$.

\begin{table}[!htbp]
\centering\small
\caption{Number and size of the matrices in each NCBI collection. Each sequence yields $68{,}200$
matrices. For each $k$, the table gives the largest size $n$ of an $n\times n$ matrix over
all sequences and $k$-mers.}
\label{tab:datasets}
\begin{tabular}{lrcrrrrr}
\toprule
 & & Number of & \multicolumn{5}{c}{Largest matrix size $n$}\\
Data set & Sequences & matrices & $k=1$ & $k=2$ & $k=3$ & $k=4$ & $k=5$\\
\midrule
NCBI 2020 & 6{,}993 & $4.8\times10^{8}$ & 471{,}093 & 199{,}357 & 76{,}537 & 30{,}562 & 13{,}715\\
NCBI 2022 & 11{,}427 & $7.8\times10^{8}$ & 385{,}600 & 156{,}334 & 62{,}610 & 25{,}913 & 10{,}864\\
NCBI 2024 & 12{,}154 & $8.3\times10^{8}$ & 552{,}677 & 226{,}962 & 97{,}064 & 43{,}577 & 20{,}266\\
NCBI 2024 (All) & 13{,}645 & $9.3\times10^{8}$ & 574{,}587 & 249{,}201 & 108{,}149 & 51{,}560 & 23{,}395\\
\bottomrule
\end{tabular}
\end{table}

The sparsity of the matrices depends on $k$. At the largest scale $\rho_{49}$ the median matrix size decreases by about a factor of four as
$k$ increases by one, while in NCBI 2024 (All) the median number of non-zero entries per row
stays between $22$ and $26$ for $k=1,2,3$. Matrices for small $k$ are therefore large and
sparse, while for $k=5$ the median matrix has between $5$ and $9$ rows and is nearly dense; a
row has at most $742$ non-zero entries (Table~\ref{tab:sparsity}). Over all scales, the $16{,}353$
distinct sequences of the four collections give $2.7\times10^{9}$ eigenvalue problems, one for each
component that needs a computation. Components with the same pattern of neighbors give the same
matrix, so that only $6.7\times10^{8}$ of these problems, about one quarter, are distinct.

\section{Numerical experiments}
\label{sec:application}
Whether the eigenvalue problems of Section~\ref{sec:qgt} are worth solving on a quantum computer depends on
how much the analysis gains from $E$, how accurately $E$ must be computed, and how the cost grows with the
size of the matrices. Sections~\ref{sec:classification}--\ref{sec:requirements} examine these aspects in turn on
the viral data, with classical values of $E$ as the reference. The viral data, however, lead only to matrices of
a special kind: the points lie on a line, so that the Laplacians are banded and classical banded solvers are
fast. Points in higher dimensions give matrices without this structure, for which a quantum computation may be
more favorable. Section~\ref{sec:channel} therefore examines the same aspects for a synthetic example whose
data are point clouds in three-dimensional space.

\subsection{Classification of viral genomes with $E$}
\label{sec:refdata}
\label{sec:classification}
The experiments use the four NCBI viral collections of Ref.~\cite{hozumi2024kmer}, whose sizes
are listed in Table~\ref{tab:datasets}. The $16{,}353$ distinct NCBI sequences were
retrieved from GenBank by accession number. All features are computed from the sequences as
in Section~\ref{sec:instantiation}, with $k=1,\dots,5$.

The invariants $\beta_0$, MEANP and STDP are obtained from Proposition~\ref{prop:closed}, and
$E$ block by block from~\eqref{eq:Ecomponents} with standard eigensolvers
(Supporting Information, Section~\ref{app:details-experiments}); the data that determine each Laplacian are described
in Section~\ref{app:S-storage} of the Supporting Information.

For classification we follow the protocol of Ref.~\cite{hozumi2024kmer}: families with fewer than $15$ sequences
are excluded, and each collection is evaluated by stratified five-fold cross-validation
repeated over $30$ random seeds, with a $5$-nearest-neighbor majority vote under the
distance~\eqref{eq:maindistance}. We report the accuracy (ACC) and the macro-averaged balanced
accuracy (BA), averaged over the seeds, for representations $\Phi(S)$ formed from subsets
of the invariants, with $r=10$.

\begin{table}[!htbp]
\centering\small
\caption{Viral classification (ACC / BA) with features computed by classical methods, for the representation
$\Phi(S)$ built from different subsets of the invariants. The last row is the published result
of Ref.~\cite{hozumi2024kmer}, which uses $\beta_0$ with a Euclidean distance on the features
rather than a Grassmannian representation. The numbers of sequences and families are those
retained after excluding families with fewer than $15$ sequences.}
\label{tab:classification}
\setlength{\tabcolsep}{4pt}
\begin{tabular}{lcccc}
\toprule
 & NCBI 2020 & NCBI 2022 & NCBI 2024 & NCBI 2024 (All)\\
Sequences / families & 6{,}810 / 57 & 11{,}066 / 78 & 11{,}635 / 109 & 13{,}160 / 120\\
\midrule
$\beta_0$ & 0.7362 / 0.7239 & 0.7491 / 0.6582 & 0.6479 / 0.6351 & 0.6650 / 0.6426\\
$E$ & 0.9024 / 0.8676 & 0.8933 / 0.8056 & 0.8692 / 0.7938 & 0.8719 / 0.7966\\
$\beta_0$, $E$ & 0.9090 / 0.8879 & 0.9016 / 0.8198 & 0.8765 / 0.8052 & 0.8769 / 0.8063\\
$\beta_0$, $E$, MEANP, STDP & 0.9131 / 0.8909 & 0.9040 / 0.8229 & 0.8805 / 0.8135 & 0.8788 / 0.8165\\
\midrule
Ref.~\cite{hozumi2024kmer} & 0.912 / 0.881 & 0.900 / 0.818 & 0.877 / 0.793 & 0.880 / 0.799\\
\bottomrule
\end{tabular}
\end{table}

Table~\ref{tab:classification} shows that the classification rests on the eigenvalue
invariant, and hence on the part of the computation that a quantum algorithm would perform.
On its own, $E$ is far more informative than the Betti number $\beta_0$: on the four collections
its accuracy is higher by $14.4$ to $22.1$ percentage points and its balanced accuracy by
$14.4$ to $15.9$ percentage points, and adding $E$ to $\beta_0$ raises the accuracy by $15.3$ to
$22.9$ percentage points. The representation with all four invariants is the most accurate of
the subsets on every collection; it exceeds the published accuracy on three of the four
collections and the published balanced accuracy on all four.

\subsection{How accurately must $E$ be computed?}
\label{sec:requiredaccuracy}
\label{sec:quantumresults}
Theorem~\ref{thm:factor-energy-estimation} estimates $E$ to a prescribed absolute accuracy. We first
bound the effect of such an error on the representation and then determine by experiment how large
it may be.

\begin{remark}[Accuracy of the representation]
\label{rem:accuracy}\label{sec:accuracy}
Replacing every $E$ by an estimate $\widehat E$ perturbs only the rows of $Z_S$ that carry this
invariant. If $|\widehat E_{x,t}-E_{x,t}|\le\varepsilon$ for all $x\in\mathcal X$ and
$0\le t<T$, then $\lVert\widehat Z_S-Z_S\rVert_F\le c_E\sqrt{MT}\,\varepsilon$, and
by~\eqref{eq:wedin}, whenever $\delta_S=\sigma_r(\widehat Z_S)-\sigma_{r+1}(Z_S)>0$,
\begin{equation}
d\bigl(\Phi(S),\widehat\Phi(S)\bigr)\le\frac{\sqrt{2MT}\,c_E\,\varepsilon}{\delta_S},
\label{eq:accuracy}
\end{equation}
so that the distance to any second object $R$ treated in the same way changes by at most
$\sqrt{2MT}\,c_E\,\varepsilon\,(\delta_S^{-1}+\delta_R^{-1})$
(Supporting Information, Section~\ref{app:S-accuracy}). When the weights differ across blocks, as in
Section~\ref{app:S-representation} of the Supporting Information, $c_E^{2}M$ is replaced by $\sum_kc_{E,k}^{2}M_k$, where
$M_k$ is the number of features in block $k$. The bound converts a tolerance on the downstream
distances into the absolute accuracy $\varepsilon$ to which the quantum computation must
estimate $E$. Whether an absolute error that exceeds small values of $E$ is acceptable depends
on the weights and on the data, and is determined by the following experiments.
\end{remark}

In the experiments we replace each positive value of $E$ by an estimate with a prescribed error, keep all other
invariants and the block weights at their classical values, and repeat the analysis. Three error
models are used: an additive error, $\widehat E=\max(E+\varepsilon u,0)$; a relative error,
$\widehat E=E(1+\varepsilon u)$; and rounding to the nearest multiple of $\varepsilon$, as for
an estimate read out with finite resolution. Here $u$ is uniform on $[-1,1]$ and independent for each
$(S,x,t)$. The additive model corresponds to an estimate with absolute accuracy $\varepsilon$, as
guaranteed by Theorem~\ref{thm:factor-energy-estimation}.

\begin{figure}[t]
\centering
\includegraphics[width=\textwidth]{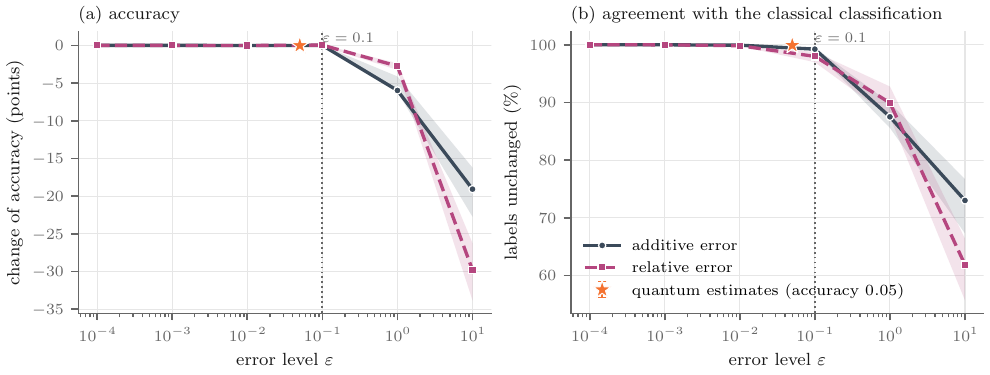}
\caption{Effect of errors in $E$ on the classification of the NCBI collections with the four
invariants. (a) Change of the accuracy, in percentage points, and (b) percentage of sequences
whose predicted label is unchanged, against the error level $\varepsilon$ of the additive (dark gray) and the
relative (magenta) error model (lines: median over the four collections; bands: range over the collections;
three repetitions averaged). The orange star marks the simulated quantum estimates (absolute accuracy
$0.05$), with the range over the collections. The dotted line is $\varepsilon=10^{-1}$. The values
are given in Tables~\ref{tab:quantum} and~\ref{tab:S-ncbigrid}.}
\label{fig:errortol}
\end{figure}

The classification tolerates an absolute error of $10^{-1}$ in $E$, and this fixes the accuracy
that the quantum computation must reach. Figure~\ref{fig:errortol} shows the accuracy and the
agreement of the predicted labels with those of the classical computation, averaged over three
repetitions, and Table~\ref{tab:S-ncbigrid} gives the complete values; the standard deviations over
repetitions are below $0.1$ percentage points of accuracy for $\varepsilon\le10^{-1}$. Up to
$\varepsilon=10^{-1}$ the accuracy changes by at most $0.09$ percentage points and the balanced
accuracy by at most $0.11$ percentage points on every collection, and at least $98.9\%$ of the
predicted labels are unchanged. A relative error of $10\%$ changes the accuracy by at most $0.10$ and the balanced accuracy by at
most $0.23$ percentage points, with at least $97.0\%$ of the labels unchanged, and rounding to multiples of $\varepsilon=1$ changes the
accuracy by at most $0.29$ percentage points. Larger additive errors degrade the
classification: at $\varepsilon=1$ the accuracy decreases by $4.1$ to $6.2$ percentage points. The
requirement is therefore definite but moderate.

We simulated the algorithm of Theorem~\ref{thm:factor-energy-estimation} classically for every
Laplacian of the $16{,}353$ NCBI sequences, $1.1\times10^{9}$ values of $E$ in all, with absolute
accuracy $\epsilon=0.05$, half of the accuracy that suffices, the cosine state as initial state, and the overlap bound
$\eta_c=0.81/(m_c-1)$, which is weaker than that of Lemma~\ref{lem:S-cosine-overlap} of the Supporting Information. The
simulation is ideal: the success probability of every threshold test is evaluated exactly, so
that the estimates are those of the algorithm with exact amplitude estimation and without noise
(Supporting Information, Section~\ref{app:S-simulation}). All estimates lie within $\epsilon$ of the classical values; the
largest error is $0.049$, the mean absolute error is $0.0047$, and the estimate is zero exactly
where $E=0$.

\begin{table}[!htbp]
\centering\small
\caption{Classification of the NCBI collections with the four invariants, with $E$ computed by
the classical eigensolver (reference values) and with $E$ estimated by the quantum algorithm of
Theorem~\ref{thm:factor-energy-estimation} ($\widehat E$, ideal classical simulation, absolute
accuracy $\epsilon=0.05$, all $1.1\times10^{9}$ values; largest error $0.049$). Agree is the
percentage of sequences whose predicted label is the same in both cases. Results for $E$ alone are
given in Table~\ref{tab:quantumresults}.}
\label{tab:quantum}
\setlength{\tabcolsep}{4pt}
\begin{tabular}{lcccc}
\toprule
 & NCBI 2020 & NCBI 2022 & NCBI 2024 & NCBI 2024 (All)\\
\midrule
\multicolumn{5}{l}{\emph{accuracy (ACC)}}\\
\quad classical eigensolver & 0.9131 & 0.9040 & 0.8805 & 0.8788\\
\quad quantum algorithm & 0.9129 & 0.9041 & 0.8804 & 0.8786\\
\addlinespace
\multicolumn{5}{l}{\emph{balanced accuracy (BA)}}\\
\quad classical eigensolver & 0.8909 & 0.8229 & 0.8135 & 0.8165\\
\quad quantum algorithm & 0.8906 & 0.8227 & 0.8134 & 0.8163\\
\midrule
Agree & 99.96\% & 99.94\% & 99.86\% & 99.86\%\\
\bottomrule
\end{tabular}
\end{table}

With $\widehat E$ in place of $E$ (Table~\ref{tab:quantum} and Figure~\ref{fig:errortol}),
the classification of Section~\ref{sec:classification} is essentially unchanged. With the four invariants, the accuracy and the balanced
accuracy change by at most $0.03$ percentage points, well below their standard deviations over
the $30$ seeds ($0.13$ to $0.16$ and $0.27$ to $0.33$ percentage points). With $E$ alone the changes are at most
$0.03$ and $0.08$ percentage points (Table~\ref{tab:quantumresults}). The agreement with four invariants lies between that of the additive error model at
$\varepsilon=10^{-2}$ and at $\varepsilon=10^{-1}$, as expected for errors bounded by $0.05$. The classical and estimated
representations are at a mean distance~\eqref{eq:maindistance} between $0.026$ and $0.032$. The accuracy requirement is therefore met by the output of the quantum algorithm
itself, not only by the error models: an estimator with the guarantee
\eqref{eq:factor-energy-guarantee} at $\epsilon=0.05$ leaves the classification essentially unchanged.

An absolute accuracy is the favorable case for the algorithm of
Theorem~\ref{thm:factor-energy-estimation}. When $E_c\le\varepsilon$, the factor
$(\sqrt{E_c}+\sqrt{\varepsilon})/\varepsilon$ in~\eqref{eq:factor-energy-degree-cost} is at most
$2/\sqrt{\varepsilon}$, so that the number of queries is
$\widetilde O\bigl(\sqrt{d_c/(\varepsilon\,\eta_c)}\bigr)$ and does not depend on $E_c$, whereas a
relative accuracy $r$ requires $\widetilde O\bigl(r^{-1}\sqrt{d_c/(E_c\,\eta_c)}\bigr)$ queries,
which grows as $E_c$ decreases. Since large blocks have small $E_c$ (Table~\ref{tab:filtration}),
this is where the difference matters.

\subsection{Growth of the quantum and classical costs with matrix size}
\label{sec:requirements}
We now ask how the cost of computing $E_c$ grows with the number $m_c$ of vertices of a component, for the
quantum algorithm and for classical solvers. The blocks of the viral Laplacians have up to
$550{,}214$ rows. By Theorem~\ref{thm:factor-energy-estimation}, the number of queries for one
block depends on $d_c$, $E_c$, the accuracy $\epsilon$ and the squared overlap $\eta_c$ of the initial state. The
first two are given by the data; we first measure the overlap and then compare the costs.

\label{sec:overlap}
The cosine state is a good initial state for most viral blocks. On $5{,}925$ eigenvalue problems from
$24$ genomes of NCBI 2024 (All), with $m_c\ge8$, its median squared overlap with the target eigenvector decreases from
$0.979$ for $k=1$ to $0.823$ for $k=5$, and exceeds $0.5$ in $93\%$ of the problems; a random state has
median squared overlap between $0.001$ and $0.020$. The eigenvector at the previous scale is
closer still, with medians between $0.994$ and $0.997$, but it has zero overlap in $18\%$ of the
problems, where $E$ is attained by a different component than at the previous scale (Supporting Information,
Section~\ref{app:S-warm}). These overlaps are measured with the computed eigenvectors. A guarantee that needs no
eigenvector is given by Lemma~\ref{lem:S-cosine-overlap} of the Supporting Information: on every
component the squared overlap of the cosine state is at least $2\cos^{2}(\pi/2m_c)/(m_c-1)$. The
measured overlap exceeds this bound by a median factor of $24$ (Supporting Information, Section~\ref{app:S-overlap}).

\begin{figure}[t]
\centering
\includegraphics[width=\textwidth]{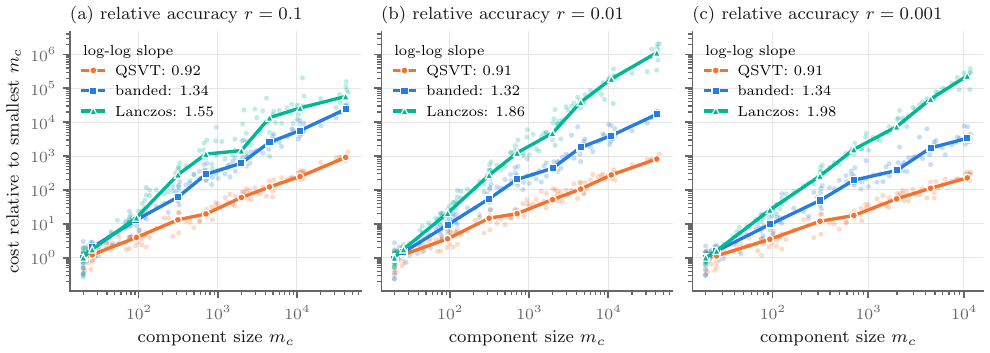}
\caption{Growth of the cost of computing $E_c$ with the number $m_c$ of vertices of the
component, for $129$ components of the NCBI collections and relative accuracy (a) $0.1$, (b)
$0.01$ and (c) $0.001$ (in (c) only the $117$ components with $m_c\le11{,}769$). Orange: calls
to $U_{F_c}$ in the QSVT threshold search, without amplitude estimation. Blue and green: floating-point
operations of banded Cholesky factorization with inverse iteration and of Lanczos iteration.
Each cost is divided by its own median over the smallest $10\%$ of
the components, so that the panels compare rates of growth and not absolute costs. Points are components, lines are medians over bins in $m_c$, and the legend
gives the least-squares slope in log-log scale.}
\label{fig:cost-scaling}
\end{figure}

Figure~\ref{fig:cost-scaling} compares the growth of the costs on $129$ components from $21$ NCBI
sequences, with $20\le m_c\le44{,}323$. Here we prescribe a relative accuracy, denoted by $r$ as in Section~\ref{sec:algorithm} (not the dimension of the subspaces). The absolute accuracy of
Section~\ref{sec:requiredaccuracy} is what the classification needs, but large blocks have small
$E_c$ (Table~\ref{tab:filtration}), so that at a fixed absolute accuracy the problem becomes easier as the block grows; a
fixed relative accuracy makes blocks of different size equally demanding. All three methods start from the
cosine state. The quantum cost is the number of calls to $U_{F_c}$ in the threshold search, and the
classical costs are the floating-point operations of a banded solver and of Lanczos iteration
(Supporting Information, Section~\ref{app:S-costscaling}). Queries and floating-point operations are different units,
so the figure shows only how fast each cost grows, not which one is smaller.

The number of queries grows as about $m_c^{0.91}$ at all three accuracies, the cost of the banded solver as about
$m_c^{1.33}$, and that of Lanczos iteration as $m_c^{1.55}$ to $m_c^{1.98}$, faster for higher
accuracy. The count of queries omits amplitude estimation, which multiplies it by a
factor of order $\eta_c^{-1/2}$. With the measured overlaps this factor is close to one and the
comparison is unchanged. With the guaranteed bound it grows as $\sqrt{m_c}$, the exponent
becomes about $1.4$, and the advantage in growth over the banded solver is lost. The slower growth of the quantum cost thus
depends on the quality of the initial state. Gate counts and qubit numbers would
require circuits for $U_{F_c}$ and for the cosine state, which are not constructed here.

\subsection{A synthetic example: detecting a pore in three-dimensional point clouds}
\label{sec:channel}
We now examine the same aspects for matrices that are large and sparse but have no band structure. To this end
we construct a synthetic example with points in three dimensions. It is independent of the viral data, and its
purpose is to show what kind of problem would favor a quantum computation.

\begin{figure}[!t]
\centering
\includegraphics[width=\textwidth]{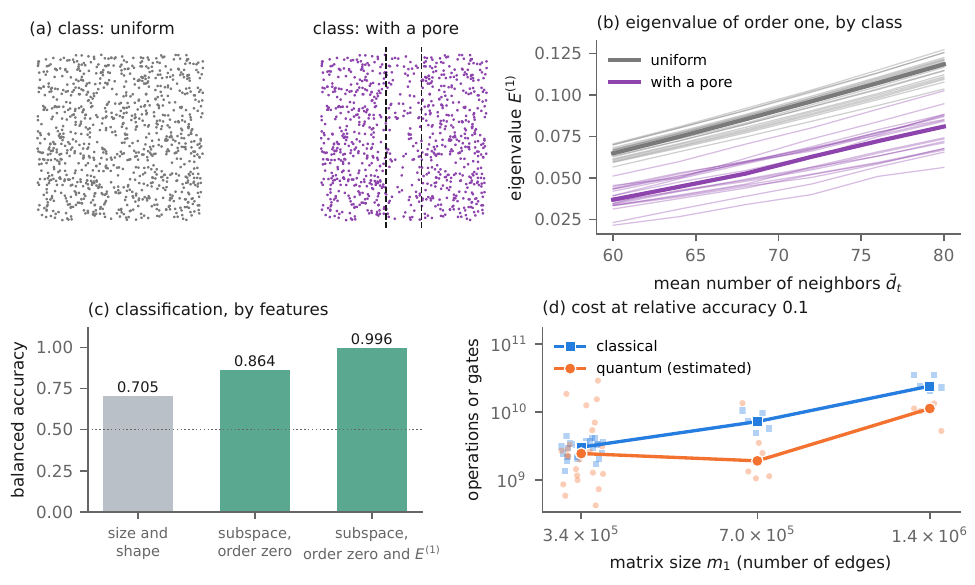}
\caption{The synthetic example. (a) The two classes to be distinguished: thin slab through the middle of a uniform cloud (gray) and of a
cloud with a pore (purple); the dashed lines mark the pore, in which only $30\%$ of the points are
kept. (b) Smallest positive eigenvalue $E^{(1)}$ of the persistent Laplacian of order one at the six
scales, for the $20$ uniform clouds (gray) and the $20$ clouds with a pore (purple); thick lines are
medians. (c) Balanced accuracy of the classification into the two classes from the size and shape of
the cloud (gray) and from Grassmannian representations (green) built from the four invariants of order zero, without
and with $E^{(1)}$; the dotted line is the accuracy of a random guess. (d) Cost of computing
$E^{(1)}$ to relative accuracy $0.1$, after the common preparation of the initial state: floating-point operations of the cheapest classical
solver (blue squares) and estimated gates of the quantum algorithm (orange circles). Small symbols
are single clouds, with both costs of a cloud at the same $m_1$, and large symbols are medians. Panels (a)--(c) use
$N_0=2.2\times10^{4}$.}
\label{fig:channel}
\end{figure}

Each data object is now a \emph{point cloud}, a finite set of points in the unit ball of $\R^{3}$, and belongs to
one of two classes (Figure~\ref{fig:channel}a). In a genome the $k$-mers are needed to turn the sequence into
point sets; a point cloud is already a point set, and no $k$-mers are used. In a \emph{uniform} cloud the points are drawn
uniformly from the ball. In a cloud \emph{with a pore} the density is reduced inside a thin
cylinder that crosses the ball, the \emph{pore}, where only $30\%$ of the points are kept; it
models a channel in an otherwise homogeneous material. The position and direction of the pore are
random, and both classes have the same distribution of the number of points. The task is to decide
whether a given cloud has a pore. The data set has $20$ clouds of each class, with about
$N_0=2.2\times10^{4}$ points per cloud; the pore then has radius $0.095$ (Supporting
Information, Section~\ref{app:S-channel}).

The Vietoris--Rips complexes and the persistent Laplacians~\eqref{eq:persistentlaplacian} are defined
for points in $\R^{3}$ exactly as in Section~\ref{sec:construction}, with the Euclidean distance. The
Laplacian of order zero acts on the points and describes how they are connected. The Laplacian of
order one, $\Delta_1=\Delta_1^{\rho,\rho}$, acts on the edges, and its kernel describes the loops
that are not filled by triangles. A pore that still contains points is not a hole, and the Betti number
$\beta_1$ rarely sees it: it is zero for $237$ of the $240$ pairs of cloud and scale. A
loop around the pore is, however, filled by few triangles only, and we therefore expect a small
positive eigenvalue of $\Delta_1$. We denote the smallest positive eigenvalue of $\Delta_1$, computed on the largest
connected component of the complex, by $E^{(1)}$; it is the counterpart of $E$ in order one.

We use $T=6$ scales $\rho_t=(\bar d_t/N_0)^{1/3}$, $\bar d_t=60,64,\dots,80$, chosen so that a point of a uniform
cloud has on average $\bar d_t$ neighbors within distance $\rho_t$. Figure~\ref{fig:channel}b
confirms the expectation: at every scale the median of $E^{(1)}$ is lower for the clouds with a pore, for
instance $0.053$ against $0.085$ at $\bar d_t=68$.

Each cloud is represented by a subspace, as in Section~\ref{sec:representation}. Its feature matrix
$Z_S\in\R^{5\times6}$ has one row for each of the four invariants~\eqref{eq:invariants} of order zero
and one for $E^{(1)}$, each scaled by its root-mean-square value over the data set. Each row is the curve of one invariant along the six scales. A genome
has $1{,}364$ point sets, one for each $k$-mer, and hence $5{,}456$ rows; a cloud is a single point set and has
only five, so that the ambient space is $\R^{5}$ and the dimension of the subspaces must be smaller than five. We use the line spanned by the leading left singular
vector, $\Phi(S)\in\Gr(1,5)$; the dimension was chosen on smaller clouds (Supporting
Information, Section~\ref{app:S-channel}). Clouds are compared through the
distance~\eqref{eq:maindistance}, and each cloud is assigned the class of its nearest training cloud in
repeated five-fold cross-validation.

The eigenvalue $E^{(1)}$ completes the information needed to recognize the pore (Figure~\ref{fig:channel}c). The balanced
accuracy of the Grassmannian representation is $0.864$ with the four invariants of order zero and
$0.996$ when $E^{(1)}$ is added ($p=0.001$ in a permutation test). For comparison, the size and shape of the cloud alone
give $0.705$, and $0.745$ together with statistics of the local density.

Unlike in the viral data, the error must be small compared with the eigenvalue itself. We apply the error models of
Section~\ref{sec:requiredaccuracy} to both $E$ and $E^{(1)}$. A relative error of $10\%$ leaves the balanced accuracy at
$0.985$ and one of $30\%$ lowers it to $0.949$. An additive error of $0.03$, less than half the median $0.072$ of $E^{(1)}$,
already lowers it to $0.947$, and one equal to this median to $0.719$. We therefore prescribe a relative accuracy of $10\%$. This is the
less favorable regime of Theorem~\ref{thm:factor-energy-estimation}, in which the number of
queries for relative accuracy $r$ grows as $r^{-1}(E^{(1)})^{-1/2}$.

The quantum algorithm of Section~\ref{sec:algorithm} carries over, because $\Delta_1$ factors in the
same way as the Laplacian of order zero:
\begin{equation}
\Delta_1=\partial_1^{\top}\partial_1+\partial_2\partial_2^{\top}=F^{\top}F,\qquad
F=\begin{pmatrix}\partial_1\\ \partial_2^{\top}\end{pmatrix},
\label{eq:order1factor}
\end{equation}
where the rows of $F$ are indexed by the vertices and the triangles and its columns by the edges.
Theorem~\ref{thm:factor-energy-estimation} uses $F_c$ only through its block-encoding and an initial
state with a known overlap bound, and it applies to $F$ with the edges in place of the vertices.
Two points differ from order zero. First, the kernel of $\Delta_1$ is not known in advance. When
$\beta_1=0$, $E^{(1)}$ is the smallest eigenvalue of $\Delta_1$ and no lifting is needed;
otherwise a classically computed basis of the kernel is lifted as in
Proposition~\ref{prop:deflation}. Second, the cosine state has no direct counterpart on the edges.
We take instead a smooth state constructed from the triangles and improve it by three iterations of a classical
preconditioned eigensolver (Supporting Information, Section~\ref{app:S-channel}).

We first check that the algorithm reaches the required accuracy, with an ideal simulation as in
Section~\ref{sec:quantumresults}. Because the simulation is expensive, it uses $40$ smaller clouds with
$N_0=1.1\times10^{4}$, constructed in the same way. Of the $240$ estimates of $E^{(1)}$, $238$ lie within $10\%$ of the
classical values; the other two belong to the instances with the smallest overlaps, below the bound
$\eta=10^{-4}$ assumed in the simulation. With all $240$ estimates in place of the classical values the classification
of the smaller clouds does not change: the balanced accuracy is $1.000$ in both cases, against $0.640$ for size and shape.

We then compare the costs of computing $E^{(1)}$ to relative accuracy $0.1$ at the scale $\bar d_t=68$, for clouds with
$N_0=1.1\times10^{4}$, $2.2\times10^{4}$ and $4.4\times10^{4}$, whose matrices $\Delta_1$ have about
$3.4\times10^{5}$, $7.0\times10^{5}$ and $1.4\times10^{6}$ rows. Both computations start from the same initial
state, whose cost is charged to both. The classical cost is the number of floating-point operations
of the cheapest of the solvers we tried, Lanczos iteration and a multigrid-preconditioned
eigensolver. The quantum cost is the number of queries of
Theorem~\ref{thm:factor-energy-estimation}, evaluated with the measured overlap, times a
nominal number of gates per query that covers sparse access to the matrix and the repeated preparation of
the initial state (Supporting Information, Section~\ref{app:S-channel}).

In the median the quantum computation is estimated to be cheaper at all three sizes
(Figure~\ref{fig:channel}d): the median ratio of the classical to the quantum cost is $1.2$, $4.3$ and
$2.6$, and the quantum cost is lower for $14$ of $24$, $5$ of $6$ and $5$ of $5$ clouds. The
quantum cost varies much more between clouds than the classical cost, because it depends on the overlap of the initial
state, and the clouds for which it is higher are those with a small overlap. With so few clouds at the larger sizes, the
ratios do not establish a trend with the size. The advantage is larger at relative accuracy $0.3$
and disappears for the smallest size at $0.03$ (Table~\ref{tab:S-kappa}).

These estimates count gates nominally and omit the circuits for the access to $F$ and error
correction. Within these assumptions, the example shows the combination of properties that favors a
quantum computation: an eigenvalue that the analysis needs, large sparse matrices without band
structure, and an initial state with sufficient overlap.

\section{Discussion}
\label{sec:discussion}
We have proposed \QGT{}, a hybrid framework in which the only spectral computation of a
Grassmannian topological representation, the smallest positive eigenvalue of each persistent
Laplacian in the filtration, is reformulated as the smallest eigenvalue of an explicit positive-definite matrix
that can be delegated to a quantum computer. On viral
genome collections we have shown that this eigenvalue is an effective feature, characterized
the eigenvalue problems that arise, and determined the error that the downstream
analysis accepts. An ideal simulation of a quantum singular value transformation algorithm
estimates all $1.1\times10^{9}$ values of $E$ to this accuracy and changes the classification accuracy
and the balanced accuracy by at most $0.08$ percentage points. On the viral components, the number of queries,
starting from the cosine state, grows more slowly with the matrix size than the operation counts of the
classical solvers. In a synthetic example with point clouds in three
dimensions, the smallest positive eigenvalue of the persistent Laplacian of order one helps to detect a pore,
must be computed to a relative accuracy of $10\%$, and is estimated to cost less on a quantum computer
than with the classical solvers we tried for most of the clouds. Together these define the matrices and the accuracy that a quantum
computation must handle, and the Laplacians and reference values provide the benchmark
against which it can be compared.

The present study has three main limitations. First, the cost of the quantum algorithm is measured by the
number of queries, and in the synthetic example by a nominal number of gates; the circuits that give access to
the matrices, the loading of the data and error correction depend on the implementation and add to this cost.
Second, the slower growth of the quantum cost relies on an initial state with sufficient overlap. The cosine
state is such a state for most of the viral components, with a squared overlap above $0.5$ in $93\%$ of the
sampled instances, but the overlap that can be guaranteed in advance is much smaller. Third, the viral
Laplacians are banded, so that classical solvers are already fast at these sizes; the evidence for a lower
quantum cost comes from matrices without this structure, in a synthetic example.

These limitations suggest three directions for future work. The first is to construct explicit circuits for
the incidence matrices and the initial states, which would turn the query counts into gate counts. The second is
to develop the approach for persistent Laplacians of higher order, whose kernels need not be trivial for point
sets in higher dimensions or for circular genomes~\cite{hozumi2024kmer}. For order $q\ge1$ the closed forms of
Section~\ref{sec:cheap} are not available and the lifting of Proposition~\ref{prop:deflation} requires a basis of
the kernel, so that quantum algorithms for Betti
numbers~\cite{lloyd2016quantum,hayakawa2022persistent,berry2024analyzing} and for the first eigenvalue above the
kernel could be used together; the synthetic example of Section~\ref{sec:channel} indicates that order one can
be favorable for the eigenvalue computation. The third is to apply Grassmannian representations to real data
given as point clouds, such as the atomic coordinates of molecules. Future applications in which the
eigenvalues are informative and the matrices are large and sparse offer the best prospect of a quantum
acceleration.

\section*{Data and code availability}
Viral sequences are from NCBI GenBank; accession lists are given in
Refs.~\cite{hozumi2024kmer,grasstop2026}. The point clouds of the synthetic example are available at
\url{https://github.com/XiangXiangJY/qGrass}. The Laplacian construction follows
Ref.~\cite{kmertopologycode}, and the Grassmannian representation and the classification follow the
GrassTop code~\cite{grasstopcode}.

\section*{Supporting Information}
Supporting Information is available at
\url{https://github.com/XiangXiangJY/qGrass}.

\section*{Acknowledgments}

 This work was supported in part by NIH grant      R35GM148196, the Georgia Research Alliance, and National Science Foundation grant DMS-2411120.

\bibliographystyle{unsrt}
\bibliography{refs}

\end{document}